\documentclass[conference]{IEEEtran}
\IEEEoverridecommandlockouts
\usepackage{cite}
\usepackage{amsmath,amssymb,amsfonts}
\usepackage{algorithmic}
\usepackage{graphicx}
\usepackage{textcomp}
\usepackage{xcolor}
\usepackage{booktabs}
\usepackage{array}
\usepackage{ragged2e}
\usepackage[protrusion=true,tracking=false]{microtype}
\IEEEaftertitletext{\vspace{-1\baselineskip}}
\begin{document}
\flushbottom
\bstctlcite{IEEEexample:BSTcontrol}

\title{Survey of AI and Security in FPGA-Enabled Systems: Instrument, Hosted Asset, and Guardian
\thanks{Corresponding author: Zuxiong Tan (zxtan@ucdavis.edu). This
research was supported by the National Science Foundation Award
\#2233893.}
\thanks{\rule{0pt}{12pt}Accepted to special session track.} \thanks{\textcopyright{} 2026 IEEE. Personal use of this material is permitted. Permission from IEEE must be obtained for all other uses, in any current or future media, including reprinting/republishing this material for advertising or promotional purposes, creating new collective works, for resale or redistribution to servers or lists, or reuse of any copyrighted component of this work in other works.}

}

\author{\IEEEauthorblockN{Zuxiong Tan, \IEEEmembership{Student Member, IEEE}}
\IEEEauthorblockA{\textit{Department of Electrical and Computer Engineering} \\
\textit{University of California, Davis}\\
Davis, CA 95616-5270, USA \\
zxtan@ucdavis.edu}
\and
\IEEEauthorblockN{Avesta Sasan, \IEEEmembership{Senior Member, IEEE}}
\IEEEauthorblockA{\textit{Department of Electrical and Computer Engineering} \\
\textit{University of California, Davis}\\
Davis, CA 95616-5270, USA \\
asasan@ucdavis.edu}
}

\maketitle

\begin{abstract}
AI acts as an instrument, a hosted asset and a guardian in FPGA security.
Holding FPGA context fixed while varying AI's relation, this survey examines research from 2018--2026.
Three findings emerge: evidence foundations and generalization conditions are uneven; implementation choices and threat assumptions jointly limit direct comparison and transfer; and interacting security roles create protection obligations for guardians themselves.
Evidence profiles distinguish board execution, classifier location and decision-path integration, while separating overlapping unseen-sample, structural-evasion and optimized-evasion evaluations.
Within the 15 studies assigned by role priority to Guardian--Admission or Guardian--Fabric, none reports budgeted, feedback-guided optimization of evasion against a deployed security detector.
The resulting agenda proposes adaptive guardian evaluation and hardening, checks of model-to-implementation correspondence, and measurement of reconfiguration as a security response, with explicit prerequisites, observable criteria and deployment responsibilities.
\end{abstract}


\section{Introduction}
\label{sec:introduction}

AI has three security relations in FPGA systems: an instrument recovering keys or localizing Trojan nodes~\cite{wang2020tandem,su2025lutlocalize}; a hosted asset exposed to architecture inference or faults~\cite{zhang2021stealing,rakin2021deepdup}; and a guardian screening circuits or triggering reconfiguration~\cite{alsaadi2024malignnoma,bommana2025dpr}.
On a cloud device, admitted hardware can change hosted and guarding models' physical conditions, so individual capabilities need not compose into protection.
Co-tenancy is decisive in only 14 of 62 primary studies (Section~\ref{sec:cross-relation}).

Adjacent surveys organize physical neural-network extraction by objectives and priors~\cite{horvath2024sokextract}, embedded-network leakage by targets and access~\cite{mendezreal2021survey}, and learned physical side-channel analysis by attack stage~\cite{picek2023sok}.
Other surveys group learned hardware attacks, countermeasures and attacks on neural-network implementations~\cite{koylu2023mlhw}, align accelerator-security lifecycles~\cite{balasub2026survey}, or examine multi-tenant FPGA trust and virtualization, including machine-learning privacy~\cite{ahmed2025mtfpga}.

Holding FPGA context fixed while varying AI's relation, we ask: \textbf{RQ1}, which capabilities, mechanisms, attacker conditions and security endpoints are demonstrated; \textbf{RQ2}, which implementations, access conditions and evaluation protocols govern comparison, reuse and transfer; and \textbf{RQ3}, which guarantees survive interaction, compilation, deployment, reconfiguration and state reuse, and which require rebuilding?
We distinguish admission from runtime guardians and separate board evidence, classifier location, decision integration and overlapping adversarial evaluations.
Section~\ref{sec:scope} fixes scope and labels; Sections~\ref{sec:instrument}--\ref{sec:guardian} answer RQ1 role by role; Section~\ref{sec:cross-relation} answers RQ2 (Section~\ref{sec:compare}) and RQ3 (Section~\ref{sec:interfaces}); Section~\ref{sec:agenda} turns the findings into three tests.

\section{Scope and FPGA-Centered Framework}
\label{sec:scope}

\begin{figure*}[t]
\centering
\includegraphics[width=\textwidth]{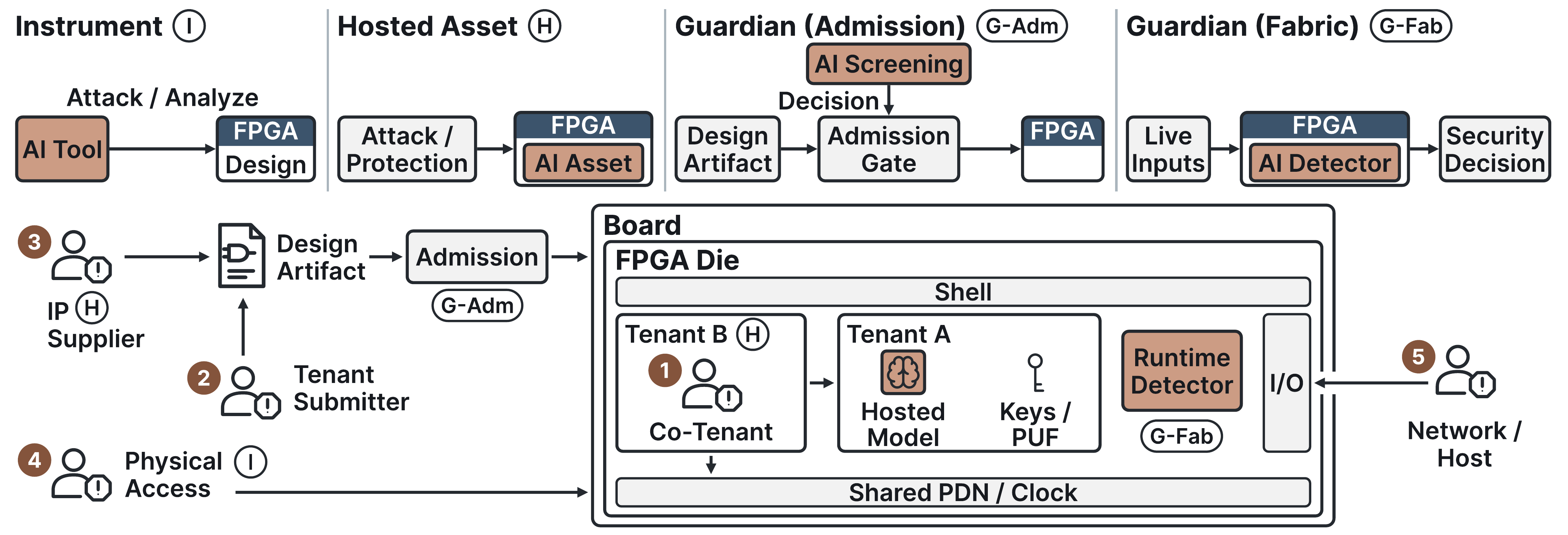}
\caption{AI roles and adversary positions in FPGA systems. Upper panels distinguish Instrument (I), Hosted Asset (H), and the admission (G-Adm) and runtime (G-Fab) branches of Guardian: admission screens designs before deployment, Fabric decides from live inputs. The lower panel locates five adversary positions in one system and links them to the roles above. Tenant boundaries need not remove coupling through the shared power-delivery network (PDN) and clock.}
\label{fig:framework}
\end{figure*}

Inclusion requires learning materially attacking, analyzing, detecting, protecting or making security decisions, or being the protected asset; an adversary, asset, violation or measurable security outcome; FPGA/eFPGA/adaptive-fabric dependence such that CPU/GPU/ASIC substitution would materially change the threat model, mechanism, deployment or conclusion; and verifiable full-text evidence.
Role-keyword searches across IEEE/ACM/Springer/Elsevier indexes, FPGA/hardware-security/systems-security venue sweeps and bidirectional citation snowballing covered 2018--17~August 2026.
Of 62 primary studies, 26 are H and 28 have 2024--2025 cited-version years.
Core synthesis requires two author-disjoint primary sources, counting each group once, or an explicit local lack-of-independent-support statement; six surveys and context references do not count.

Figure~\ref{fig:framework} distinguishes learning applied to FPGA hardware (I), attacked/protected hosted models (H), and security decisions for other assets before deployment (G-Admission) or at runtime (G-Fabric); priority is H, G, I.
Palumbo configures and measures targets before pre-deployment classification, with ambiguous feature provenance and no reported integrated preconfiguration gate~\cite{palumbo2022bitstream}.
A role does not fix where the learning runs; classifier location is recorded separately (Section~\ref{sec:guardian}).

Figure~\ref{fig:coverage} assigns one principal measured asset and one decisive access label per study; secondary tags add no counts.
Its eight assets are \emph{Keys/PUF}: cryptographic keys, physically unclonable function (PUF) responses and authentication behavior; \emph{Hardware design/IP}: design, netlist, bitstream and accelerator RTL/IP confidentiality or integrity; \emph{Model architecture/mapping}: architecture, folding, dataflow and hardware mapping; \emph{Model weights}: learned parameters; \emph{Inference I/O}: particular inputs and output values/classes; \emph{Computation integrity/availability}: victim computation without a more specific primary asset; \emph{Protected system}: system security outside preceding concrete categories; and \emph{Detector decision}: attacks on or security evaluation of a guardian's own decisions, excluding ordinary detection alone.
Access labels are Co-tenant on chip, Physical/clock control, Query/data only, Design submitter, Supply chain \& tools and Network/host access.
Clock control need not imply physical proximity, and host execution need not imply remote infection. Defenses are coded by the attacker they were evaluated against and the asset they protect.

For Guardian studies we additionally record whether the screened target (Admission) or the detector/protector circuit (Fabric) ran on a board, where the classifier ran (offline CPU, board processor, programmable logic, host or unknown), whether the decision was integrated into a deployment path, and which adversarial evaluations were reported.
These evaluations, namely unseen-sample generalization, structural evasion and budgeted optimization of evasion against the deployed detector, may overlap, and an unreported evaluation is not evidence of absence.
FPGA-specific conditions, namely configuration, tenant circuits, user microarchitectures and reallocatable fabric, explain attacker conditions but add no inclusion test.
Query/data access crosses Figure~\ref{fig:framework}'s adversary positions, and reading versus perturbing one medium may require different permissions.

\section{Instrument}
\label{sec:instrument}

Table~\ref{tab:comparisons} compares FPGA-dependent learning attacks and analysis by prerequisites and security endpoints.

\begin{table*}[t]
\caption{Contrasts in attack prerequisites, security endpoints, and defense scope.}
\label{tab:comparisons}
\centering
\footnotesize
\setlength{\tabcolsep}{3pt}
\begin{tabular}{@{}>{\RaggedRight\arraybackslash}p{82pt}>{\RaggedRight\arraybackslash}p{78pt}>{\RaggedRight\arraybackslash}p{90pt}>{\RaggedRight\arraybackslash}p{118pt}>{\RaggedRight\arraybackslash}p{124pt}@{}}
\toprule
\textbf{Contrast} & \textbf{Target} & \textbf{Threat / access} & \textbf{Method / outcome} & \textbf{Evidence limits} \\
\midrule
\textbf{Key recovery}\par Wang~\cite{wang2020tandem}\par Fukuda~\cite{fukuda2025multibit} &
FPGA AES keys; Fukuda's FPGA uses countermeasures &
Known-key profiling clone; non-profiled physical traces &
Profiled inference; non-profiled multi-bit learning; key recovery &
Classification accuracy is not key recovery; profiling/\allowbreak counter\-measures differ \\
\addlinespace[2pt]
\textbf{Trojan detection}\par Wu~\cite{wu2023lutgnn}\par Dofe~\cite{dofe2024nlptrojan} &
Whole-design Trojan presence &
Accessible RTL/gate-level source versus encoded bitstream only &
Graph neural network on LUT graphs versus recurrent network on bitstream text &
Inherited benchmark labels; held-out splits are not new circuit families or tool flows \\
\addlinespace[2pt]
\textbf{Model extraction}\par Zhang~\cite{zhang2021stealing}\par Dubey~\cite{dubey2022highfidelity} &
Model architecture; first three weights &
Passive co-tenant versus co-tenant with known inputs/\allowbreak hyper\-parameters &
Remote power analysis: architecture inference or differential weight recovery &
Transfer to designs without explicit multiply--accumulate is unestablished~\cite{umuroglu2020logicnets} \\
\midrule
\textbf{Masking}\par\cite{dubey2020bomanet,dubey2022modulonet} &
Model weight secrecy &
Inference power traces &
Boolean masking/\allowbreak modular arithmetic; leakage resistance &
Complementary; gadget proofs do not certify engines \\
\addlinespace[2pt]
\textbf{Integrity}\par\cite{luo2024deepshuffle,ordonez2024recompute} &
Correct outputs under injected faults &
Co-tenant faults or clock control &
Transmission shuffling or recomputation; retained/\allowbreak recovered accuracy &
DeepShuffle tests adaptation; independent cloud replication unreported \\
\addlinespace[2pt]
\textbf{Reconfiguration}\par\cite{ahmadi2023fpgapatch,bommana2025dpr} &
AES keys &
Repeated AES runs; power traces &
Detector-free rotation; CNN power-attack detection and triggered changes; effort/\allowbreak residual leakage &
Rotation attacks succeed; Bommana: qualitative residual protection \\
\addlinespace[2pt]
\textbf{Admission screening}\par Elnaggar~\cite{elnaggar2022maliciouscircuits}\par BLADEI~\cite{stahlesmith2026screening} &
Malicious bitstreams before deployment &
Design-submitter position; decrypted integer representation versus raw bitstream &
Two-stage classifier (30.4\% false positives) versus categorized screening (macro F1 0.91) &
No integrated admission gate reported; programmable-logic latency is a high-level synthesis estimate \\
\bottomrule
\end{tabular}
\end{table*}

\subsection{Profiling Access and Key Recovery}
AES attacks illustrate different grants: Wang and Dubrova profile a controllable victim-like device~\cite{wang2020tandem}; Fukuda uses multi-bit labels without profiling, evaluating unprotected AES on ASIC and countermeasures on FPGA~\cite{fukuda2025multibit}.
Khairallah and Yap recover both Princev2 round keys from fewer than 20,000 chosen-plaintext attack traces on a single-cycle FPGA implementation, while conventional correlation analysis converges to a wrong key nibble~\cite{khairallah2025singlecycle}.
Hasnain's CNN recovers all 16 AES bytes with 570 attack traces from the existing, physically acquired SASEBO-GII AES-HD corpus, not new remote co-tenant measurements~\cite{ali2023mlpa}.
Three of these four attacks use profiling; different implementations and grants prevent attributing gains to learning alone.

Aftowicz iteratively retrains regularized networks on noisy labels from one physically measured elliptic-curve scalar multiplication (ECSM) trace without known-key profiling~\cite{aftowicz2024eccml}.
The best FPGA power-trace scalar-bit candidate improves from 88\% to 98\% correctness, with regularization sensitivity; recovery stops at scalar-bit candidates rather than the full scalar.
Bauer instead detects physical preparation for side-channel analysis using on-chip load responses and voltage/temperature sensors to detect cooling removal for electromagnetic analysis or shunt insertion for power measurement, with classification on the SoC processor~\cite{bauer2024scadetect}.
Key recovery or guessing entropy, rather than classification accuracy, is the endpoint that certifies an attack~\cite{picek2019imbalance}: restricted-key-set ECC bit classification~\cite{mukhtar2019eccfpga} and Chinbat's shunt-measured CW305 Kyber number-theoretic transform (NTT) coefficient-pair classification measure different endpoints~\cite{chinbat2025kyber}.
Chinbat's CNN-4 reaches 96.64\% without point-of-interest selection versus 95.25\% with it, and stops short of full secret-key recovery.

Picek lists DPAv2, AES\_HD\_MM and AES\_HD as three fixed-key SASEBO-GII FPGA datasets~\cite{picek2023sok}, and Hasnain uses AES-HD~\cite{ali2023mlpa}; these entries are not a field census, and cross-key, cross-device and cross-design tests remain distinct from sample generalization.
Gurram's agent workflow requires explicit grants, including a known target key for de-obfuscation~\cite{gurram2026agentsca}.

\subsection{Different Grants Against PUFs}
Learning attacks on PUFs differ in the access they are granted, which response accuracy alone hides.
Yu needs target-bitstream extraction/modification and a controlled profiling device; redundant flip-flops enable single-victim-trace APUF response classification in the matched-modification case~\cite{yu2020profiledpuf}.
Fei reduces structural priors while retaining challenge--response access~\cite{fei2024delaypuf}; Nozaki uses locally probed electromagnetic leakage from a Spartan-6 2-XOR APUF with 40 added toggling flip-flops: its SVM reaches 87\% response prediction with 1,000 training challenge--response examples and ten-measurement waveform averaging~\cite{nozaki2018emxorpuf}; Sayadi instead chooses correlated challenges without power or timing leakage~\cite{sayadi2025chosenchallenge}.

Gao jointly learns responses, power and reliability labels in simulation; hardware-derived validation constructs delays from public ring-oscillator frequencies rather than from measured silicon power leakage~\cite{gao2023mlmsa}.
Wisiol's common-framework neural comparison reduces challenge--response requirements for larger XOR-APUFs using simulated/reused data; separate Artix-7 measurements validate feed-forward attacks, including a 10-loop case requiring 770,000 challenge--response pairs~\cite{wisiol2021xorrevisited}.
Security under its passive random-challenge attacker holds only for that attacker.
Gains should be attributed to learning only after the primitive, the query selection and the leakage access are held fixed; a dataset labeled as FPGA-derived does not by itself specify which physical observations were made.

\subsection{What Makes a Detection Label Valid?}
Trojan detectors report accuracy on benchmark suites whose labels and splits are inherited; what those numbers establish depends on label validity.
TrojanSAINT reports average true-positive/true-negative rates of 78\%/85\% on unknown Trojans and unseen designs~\cite{lashen2023trojansaint}, not an accuracy decline; Krieg's validity framework accepts three of 83 examined Trust-Hub benchmarks from a 106-benchmark suite~\cite{krieg2023trusthub}.
Label validity and generalization are therefore separate questions from fit.
Wu classifies whole designs using LUT graphs synthesized from accessible RTL/gate-level source~\cite{wu2023lutgnn}; Su localizes nodes, without requiring training-label references at inference~\cite{su2025lutlocalize}.
MultiSAINT separates clean/infected pairs in a held-out circuit-file split, which leaves other circuit families and tool flows untested~\cite{yanti2026multisaint}.
Dofe applies supervised RNN/LSTM detection directly to encoded Artix-7 bitstreams without Trojan activation or netlist reconstruction~\cite{dofe2024nlptrojan}.
Ribes combines simulation/implementation features, counters and board temperature for detection/classification of four Trojans inserted into an Ibex RISC-V core; XGBoost with all features yields 100\% detection/classification, whereas counters alone yield 53.5\% detection and 33.5\% classification on a test distribution with 50\% clean samples~\cite{ribes2024riscvtrojan}.
Reusing these detectors for admission screening therefore requires matching endpoints, features and truth sources.

\section{Hosted Asset}
\label{sec:hosted}

\subsection{What Extraction Recovers}
Table~\ref{tab:comparisons} separates recovered objects and prerequisites.
Zhang passively infers architecture without input control or weight recovery~\cite{zhang2021stealing}; Dubey targets the first three weights with known inputs/hyperparameters~\cite{dubey2022highfidelity}.
Meyers recovers folding/neuron counts with profiling and known execution boundaries~\cite{meyers2022folding}; Lomet infers folding/quantization with known framework/model, synchronized sensors and configuration profiling~\cite{lomet2025dataflow}.
LogicNets' truth-table operations/weights lack explicit multiply--accumulate datapaths, limiting operation-specific extraction transfer~\cite{umuroglu2020logicnets}.

Moini recovers foreground/background through co-located voltage sensors and repeated execution of one input~\cite{moini2021remotebnn}; Reibold reconstructs speech knowing accelerator, model, weights and preprocessing~\cite{reibold2026talking}.
Moini requires permitted multi-tenancy; Reibold emulates it with separate placement regions.
Huegle trains on known inputs and profiling-FPGA voltage traces, then reconstructs images from synchronized co-located time-to-digital converter (TDC) traces on another FPGA~\cite{huegle2023power2picture}.
Reclassification of recovered PYNQ-Z1 images reaches 94.6--96.4\% on MNIST but only 65.0\% in the best Fashion-MNIST case.
Meyers instead distributes a maliciously trained model whose output leakage is amplified using profiling traces and hardware-aware loss terms, observed through a co-located voltage sensor~\cite{meyers2025exfil}.
With ten-trace averaging on MNIST MLP-256, output recovery rises from 56\% (benign model) to 89\% (Trojan model); the gain comes from a planted model, leaving passive extraction from an intact model untested.

Gongye physically measures electromagnetic leakage of encrypted structure/scheduling~\cite{gongye2024encdpu}; Wei uses external power for passive background recovery and actively profiled template attacks~\cite{wei2018iknow}.
Tian's AWS F1 TDC kernel auto-triggers shared-power sensing of accelerator activity/matrix shapes under assumed attacker/victim co-residence~\cite{tian2023practical}.
Yoshida uses controlled inputs and physical electromagnetic probing of a simple three-layer FPGA MLP, recovering 19 of 20 eight-bit weights from 60,000 traces at one probe position~\cite{yoshida2019cema}.
Hou's input-triggered Trojans alter interconnections~\cite{hou2024interconnect}; Warnecke needs design access for insertion and model access/programming to replace streamed parameters~\cite{warnecke2024evil}.
Neither attack is query-only against intact hardware.

\subsection{Coupling Does Not Grant Clock Control}
Co-tenant coupling supplies power disturbance, not clock control, and the fault results below differ accordingly.
Boutros observes no accuracy loss for its dense 16-bit model under voltage disturbance within tested safe timing; higher frequencies can violate control timing~\cite{boutros2020neighbors}.
The immunity holds only within the tested timing margin.
Deep-Dup duplicates weight transfers through co-tenant power loading using transfer-type knowledge, test samples and output queries~\cite{rakin2021deepdup}; DeepStrike profiles execution to time glitches without victim input/output access~\cite{luo2021deepstrike}.
With clock control, Ordonez targets a class set~\cite{ordonez2024derailed}, whereas Malik's class-skip leaves the destination uncontrolled~\cite{malik2025precision}.
Clock control requires more than passive co-tenancy, and each attack defines its own success event, so attack rates are incomparable.

\subsection{Three Layers of Protection}
One group's Boolean-masked BoMaNet~\cite{dubey2020bomanet} and modular-arithmetic/mixed-masked ModuloNET~\cite{dubey2022modulonet} test first-order parameter leakage under chosen inputs, leaving input privacy and replication untested.
Gadget proofs differ from whole-engine leakage tests; ModuloNET's conversion gadgets have weaker proof scope than its ML gadgets.
DeepShuffle shuffles weight transmission against co-tenant faults~\cite{luo2024deepshuffle}; Ordonez permutes/selectively recomputes final outputs against controlled clock glitches~\cite{ordonez2024recompute}.
A defense-aware co-tenant's expanded Deep-Dup search population, with unlimited rounds, still degrades per-inference-shuffled accuracy at increased inference cost~\cite{luo2024deepshuffle}; the target is the model, not a detector decision.
Neither board study shows replication in a deployed multi-tenant setting.
Liu's Trojan-trigger randomization and computation/interconnect correction use behavioral simulation~\cite{liu2024twolevel}.

FPGA-Patch proactively rotates perturbed/repaired AES S-box variants, raising attack effort, although additional traces still reveal a key byte~\cite{ahmadi2023fpgapatch}; Bommana instead triggers partial reconfiguration through an FPGA CNN, with qualitative residual key-recovery protection~\cite{bommana2025dpr}.
REDACTOR protects accelerator-control IP through eFPGA redaction against netlist-plus-oracle access~\cite{baddour2025redactor}.
UniGuard detects hosted-model threats from on-chip power traces~\cite{yan2024uniguard}; its adaptive test appears in Section~\ref{sec:guardian}.
Chen's unmodified-compiler numerical backdoors have been evaluated only on CPUs/GPUs~\cite{chen2026compilerbackdoor}.

\section{Guardian}
\label{sec:guardian}

Table~\ref{tab:guardian} separates board execution, classifier location, authorization and adversarial evaluation.

\begin{table}[t]
\caption{Evidence reported by the 15 Guardian studies.}
\label{tab:guardian}
\centering
\footnotesize
\setlength{\tabcolsep}{2pt}
\begin{tabular}{@{}>{\RaggedRight\arraybackslash}p{42pt}>{\RaggedRight\arraybackslash}p{101pt}>{\RaggedRight\arraybackslash}p{101pt}@{}}
\toprule
\textbf{Field} & \textbf{G-Admission ($n=7$)} & \textbf{G-Fabric ($n=8$)} \\
\midrule
Input &
Bitstreams, netlists, metadata, configuration payloads &
Packets, vehicle-bus frames, host behavior \\
Decision point &
Before deployment; Palumbo measures a configured board~\cite{palumbo2022bitstream} &
During execution of the detection pipeline \\
Classifier &
4 host CPUs; 1 board Arm; 2 unspecified &
PL inference; two final-decision locations unspecified \\
Executor &
Provider controlling configuration or deployment &
Operator controlling network, vehicle or host \\
Board evidence &
4/7 screened target circuits run on boards &
7/8 detection/protection circuits run on boards \\
Admission gate &
7/7 NR: integrated admission gate &
Not applicable: run-time detection pipelines \\
Held-out tests &
7/7 reported, including ordinary sample holdouts &
7/8 reported, including ordinary sample holdouts \\
Structural tests &
5/7 reported: fixed-check bypass, structure hiding &
8/8 NR: intentional malicious-structure changes \\
Optimized evasion &
7/7 NR: budgeted deployed-detector evasion &
8/8 NR: budgeted deployed-detector evasion \\
Response &
Proposed rejection, placement constraints or diagnosis &
Classify or alert; one detector-driven reconfiguration~\cite{bommana2025dpr} \\
\bottomrule
\end{tabular}
\par\smallskip\RaggedRight
PL: programmable logic; NR: not reported, not evidence of absence. Evaluation categories may overlap. Optimized evasion denotes feedback-guided optimization against a deployed security detector under an explicit attack budget.
\end{table}

\subsection{Admission Is a Decision Chain}
Admission runs from screening to an authorization decision; we track where each study's evidence stops along that chain.
BLADEI screens raw bitstreams without source, netlists or vendor-specific reverse engineering; categorized 80/20 testing of 1,383 reengineered Trust-Hub bitstreams gives macro F1 0.91~\cite{stahlesmith2026screening}.
Measured Arm software on PYNQ-Z1 averages 16.4~s, 92\% in preprocessing; the proposed programmable-logic preprocessing latency of about 46~ms remains a high-level synthesis (HLS) estimate awaiting board measurement.
Elnaggar's two-stage preconfiguration classifier uses decrypted integer representations; its random 70/30 split yields 30.4\% false positives and excludes dispersed ring-oscillator stages across windows~\cite{elnaggar2022maliciouscircuits}.
Chaudhuri detects malicious windows then diagnoses power-waster type off-chip~\cite{chaudhuri2023diagnosis}; both Chaudhuri studies include ISCAS/ITC/EPFL circuits~\cite{chaudhuri2023diagnosis,chaudhuri2024stealthy}.
MaliGNNoma/Meta-Scanner combine benchmark circuits and constructed power wasters~\cite{alsaadi2024malignnoma,nassar2024metascanner}; Palumbo uses a Trojan-injected soft processor~\cite{palumbo2022bitstream}.
Inherited circuit names leave label equivalence and split independence open.

Four of seven run screened targets on boards: Palumbo, dispersed-oscillator detection, MaliGNNoma and Meta-Scanner~\cite{palumbo2022bitstream,chaudhuri2024stealthy,alsaadi2024malignnoma,nassar2024metascanner}.
Fabric's seven of eight instead run detection/protection circuits.
Meta-Scanner derives its labels from observed ZCU102 crashes~\cite{nassar2024metascanner}.
These ratios describe reported evidence rather than assurance levels.
Palumbo configures targets before pre-deployment screening, with conflicting board/simulation feature descriptions.
Chaudhuri's classifiers, MaliGNNoma and Meta-Scanner run on host CPUs; Stahle-Smith measures board-Arm software.
Elnaggar/Palumbo leave processors unspecified.
All seven Admission studies leave programmable-logic classification and a measured classification-to-deployment authorization chain unreported, a reporting gap rather than an impossibility.

\subsection{Detection Quality and Runtime Response}
LogicNets, PolyLUT and NeuraLUT-Assemble compare UNSW-NB15 accuracy/cost without explicit threat models, false-positive rates or attacker tests~\cite{umuroglu2020logicnets,andronic2023polylut,andronic2025neuralut}.
Susskind's institutional full manuscript reports 1.57\% false positives and 0.10\% false negatives under a 2:1 normal-to-attack test ratio, without an informed adversary~\cite{susskind2023fwiw}; synthetic data may miss real traffic.
Among eight Fabric studies, Le Jeune's two-bit CNN, compiled with the FINN dataflow framework, processes bounded CICIDS2017 flow buckets, retaining 99.41\% accuracy and a 97.26\% detection score on presorted flows, which leaves live deployment untested~\cite{lejeune2021realtime}.
Ioannou uses an MLP for network attacks~\cite{ioannou2019zynqnids}; Pham-Quoc integrates feature extraction and anomaly inference in an FPGA NIDS server~\cite{phamquoc2023anomaly}.
Its NSL-KDD ADA evaluation detects 12,209 of 12,833 attack packets, with 90.87\% accuracy, 4.86\% false negatives and 14.76\% false positives.
Khandelwal's concurrent quantized MLPs process CAN windows from an actual-vehicle corpus with injected attacks~\cite{khandelwal2022idsecu}; the benign-trained follow-up tests four held-out attack types, not optimized evasion~\cite{khandelwal2023zeroday}.
Farooq feeds padded/truncated raw packets to LUT networks; throughput comes from post-implementation timing, not board execution~\cite{farooq2025rawpacket}.
Gajjar learns XGBoost ransomware detectors from air-gapped OS/hardware-counter observations; under host orchestration, measured Alveo-card inference executes the final sigmoid/comparison~\cite{gajjar2024rdfaxid}.
Ioannou and the zero-day study leave score-to-label placement unspecified.
Only Bommana reports detector-triggered reconfiguration, an FPGA CNN triggering MicroBlaze-controlled AES reconfiguration (Section~\ref{sec:hosted})~\cite{bommana2025dpr}.
Detection quality, hardware cost and response efficacy therefore need separate assessment.

\subsection{What Adaptive Evaluation Tests}
Unseen-sample generalization, structural evasion and budgeted feedback-guided optimization can overlap.
Meta-Scanner's hidden logic and Chaudhuri's dispersed oscillators test structural concealment; the latter targets window-based screening without query-guided optimization~\cite{nassar2024metascanner,chaudhuri2024stealthy}.
None of the 15 priority-assigned Guardian studies reports budgeted, feedback-guided optimized evasion against its deployed security detector; this does not negate structural tests or describe all 62 primary studies.

UniGuard (H) uses natural evolution strategies with known defense mechanism, unknown detector parameters and power-trace detector-loss feedback, requiring unchanged victim predictions~\cite{yan2024uniguard}.
With perturbations bounded by $1/255$ and at most 65,536 optimization queries, observed benign-classification rate remains near zero; 100 repeated traces per step make this different from total physical-acquisition cost.
PWNN~\cite{xu2026pwnn} and NetDeTox~\cite{wang2026netdetox} motivate, but do not demonstrate, combined FPGA admission evasion; Section~\ref{sec:interactions} lists the conditions for combining them.
Admission compromise means acceptance with retained harm rather than score change alone.

\section{Cross-Relation Findings and Coverage}
\label{sec:cross-relation}

\begin{figure}[t]
\centering
\includegraphics[width=\columnwidth]{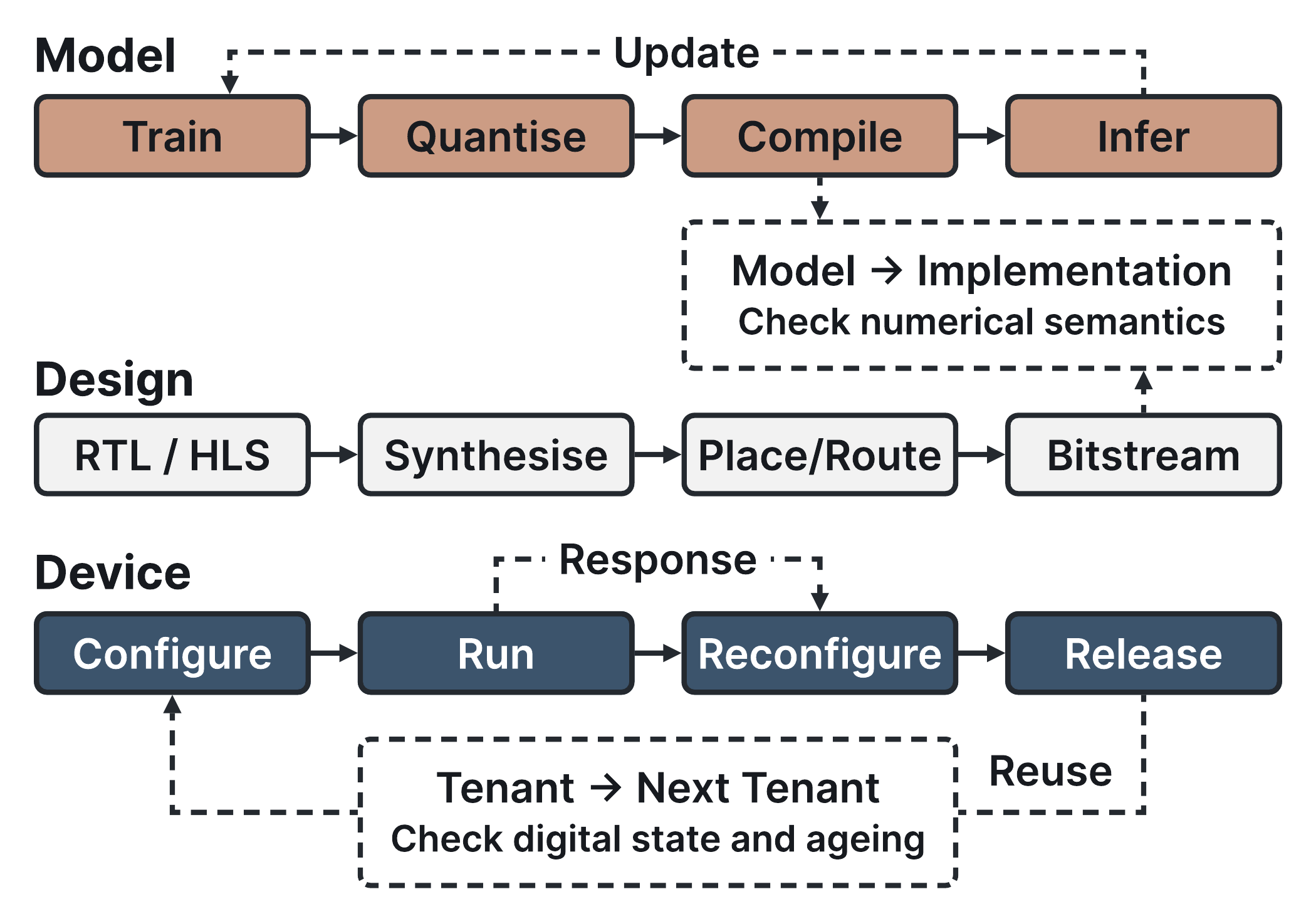}
\caption{Model, design, and device lifecycles with two assurance interfaces (dashed boxes): correspondence between accepted model semantics and the implementation, and residual digital state and analog aging across tenant reuse. Update, response, and reuse paths mark transitions at which prior guarantees require re-evaluation (Section~\ref{sec:interfaces}).}
\label{fig:lifecycle}
\end{figure}

Figure~\ref{fig:lifecycle} separates model, design and device lifecycles and two assurance interfaces.

\begin{figure}[t]
\centering
\includegraphics[width=\columnwidth]{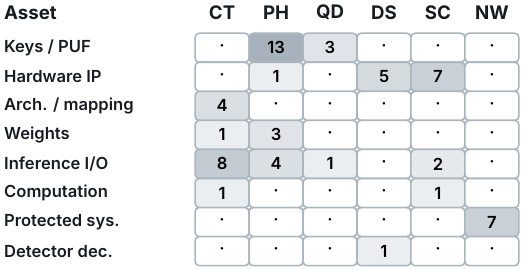}
\caption{Primary assignments of 62 studies; Section~\ref{sec:scope} defines the eight asset rows. CT: co-tenant on chip; PH: physical/clock control; QD: query/data only; DS: design submitter; SC: supply chain/tools; NW: network/host access. Cell values and parenthesized group totals count studies, not reference numbers. Members by cell: Keys / PUF: PH~\cite{aftowicz2024eccml,ali2023mlpa,bauer2024scadetect,bommana2025dpr,chinbat2025kyber,fukuda2025multibit,gao2023mlmsa,gurram2026agentsca,khairallah2025singlecycle,mukhtar2019eccfpga,nozaki2018emxorpuf,wang2020tandem,yu2020profiledpuf} (13), QD~\cite{fei2024delaypuf,sayadi2025chosenchallenge,wisiol2021xorrevisited} (3); Hardware design / IP: PH~\cite{gongye2024encdpu} (1), DS~\cite{alsaadi2024malignnoma,chaudhuri2023diagnosis,elnaggar2022maliciouscircuits,nassar2024metascanner,stahlesmith2026screening} (5), SC~\cite{baddour2025redactor,dofe2024nlptrojan,palumbo2022bitstream,ribes2024riscvtrojan,su2025lutlocalize,wu2023lutgnn,yanti2026multisaint} (7); Model architecture / mapping: CT~\cite{lomet2025dataflow,meyers2022folding,tian2023practical,zhang2021stealing} (4); Model weights: CT~\cite{dubey2022highfidelity} (1), PH~\cite{dubey2020bomanet,dubey2022modulonet,yoshida2019cema} (3); Inference I/O: CT~\cite{boutros2020neighbors,huegle2023power2picture,luo2021deepstrike,luo2024deepshuffle,meyers2025exfil,moini2021remotebnn,rakin2021deepdup,reibold2026talking} (8), PH~\cite{malik2025precision,ordonez2024derailed,ordonez2024recompute,wei2018iknow} (4), QD~\cite{yan2024uniguard} (1), SC~\cite{hou2024interconnect,warnecke2024evil} (2); Computation integrity / availability: CT~\cite{xu2026pwnn} (1), SC~\cite{liu2024twolevel} (1); Protected system: NW~\cite{farooq2025rawpacket,gajjar2024rdfaxid,ioannou2019zynqnids,khandelwal2022idsecu,khandelwal2023zeroday,lejeune2021realtime,phamquoc2023anomaly} (7); Detector decision: DS~\cite{chaudhuri2024stealthy} (1). Empty cells denote no primary assignment in this corpus, not an absence of research.}
\label{fig:coverage}
\end{figure}

Figure~\ref{fig:coverage} assigns each of 62 primary studies one principal-endpoint/access cell.
Six of 16 occupied cells have one study, not independent support; empty cells mark no primary assignment, not absent research or secondary capabilities.

\subsection{Compare Conditions Before Combining Capabilities}
\label{sec:compare}
Horv\'ath infers input classes, not pixels, from labeled FPGA electromagnetic traces without target architecture or exact parameters~\cite{horvath2024sokextract}; architecture--weights--input is therefore not a universal dependency sequence.
Zhang's architecture elements, Meyers' neuron counts and Lomet's folding or quantization labels share per-parameter exact-match evaluation~\cite{zhang2021stealing,meyers2022folding,lomet2025dataflow}.
Their objects, configurations and grants differ: Zhang's passive observation lacks input control; Meyers and Lomet require profiling with known boundaries or synchronization.
Their reported percentages are therefore not interchangeable.
Lifecycle benchmarks are proposals, not experiments~\cite{balasub2026survey}; shared-design tests must match target, implementation, observation/control, profiling and budget.

\subsection{Test Interactions Between Security Roles}
\label{sec:interactions}
PWNN's harmful designs passing tested vendor checks and NetDeTox's feedback-guided function-preserving ASIC netlist rewrites motivate, but do not demonstrate, combined FPGA admission evasion~\cite{xu2026pwnn,wang2026netdetox}.
The hypothesis requires compatible observable representations, permitted transformations, feedback budgets and retained post-implementation harm.
A runtime guardian as an extraction target likewise requires residence, observation, implementation, input-control and budget conditions; LogicNets' truth tables warn against assuming multiply--accumulate-specific leakage transfers~\cite{umuroglu2020logicnets}.
Direct evasion is an alternative; extraction-assisted comparisons must charge extraction to the total budget.
Assigned responsibilities span providers' screening~\cite{alsaadi2024malignnoma}, tenants' weight-transmission shuffling~\cite{luo2024deepshuffle}, suppliers' IP redaction~\cite{baddour2025redactor}, and operators' runtime response~\cite{bommana2025dpr}.

\subsection{Recheck Guarantees at Lifecycle Interfaces}
\label{sec:interfaces}
Guarantees established at one lifecycle interface need rechecking at the next.
ShEF authenticates device, kernel and accelerator bitstream and supplies runtime secure I/O/isolation, trusting manufacturer, IP vendor and toolflow rather than cloud provider~\cite{zhao2022shef}; this does not establish accepted-model numerical correspondence.
Chen exploits numerical inconsistencies in unmodified compilers on CPUs/GPUs, not FPGAs~\cite{chen2026compilerbackdoor}.
Pentimento observes bias-temperature-instability residue despite provider digital wiping, assuming a known physical skeleton and, for prior-user recovery, reacquiring the same FPGA~\cite{drewes2024pentimento}.
Thus compilation, deployment, reconfiguration and reuse require distinct checks of artifact identity, numerical behavior and digital/analog state.

\section{Research Agenda}
\label{sec:agenda}

Table~\ref{tab:agenda} specifies three proposed tests and responsible actors.

\begin{table*}[t]
\caption{Three research directions with explicit prerequisites and observable security criteria.}
\label{tab:agenda}
\centering
\footnotesize
\begin{tabular}{@{}>{\RaggedRight\arraybackslash}p{96pt}>{\RaggedRight\arraybackslash}p{110pt}>{\RaggedRight\arraybackslash}p{88pt}>{\RaggedRight\arraybackslash}p{100pt}>{\RaggedRight\arraybackslash}p{74pt}@{}}
\toprule
\textbf{Inherited mechanism} & \textbf{Prerequisite} & \textbf{Test or defense} & \textbf{Observable criterion} & \textbf{Actor} \\
\midrule
Malicious designs and manipulated inputs confronting learned security decisions~\cite{xu2026pwnn,alsaadi2024malignnoma,wang2026netdetox} &
Loadable designs retaining physical harm; feedback, input access, total query budget &
Ordinary versus adaptive designs; direct versus extraction-assisted evasion; matched budgets &
Harm with admission or missed detection; false alarms, response efficacy, total cost &
FPGA vendors assess screens; cloud operators assess deployments \\
Authenticated artifacts versus compiled numerical behavior~\cite{zhao2022shef,chen2026compilerbackdoor} &
Small quantized operator; declared numerical semantics; accessible FPGA implementation &
Identity versus numerical checks; benign and tampered implementations &
Mismatches, proof coverage and cost; test vectors do not prove equivalence &
Compiler developers and FPGA verification teams \\
Rotation and detector-triggered reconfiguration; digital erasure versus analog residue~\cite{ahmadi2023fpgapatch,bommana2025dpr,drewes2024pentimento} &
Detection signal, reconfiguration permission, and control of placement and tenant state &
Relocate after detection; test recalibration, state preservation, erasure, and residual coupling &
Residual attack success, response latency, downtime, calibration cost, state correctness &
FPGA vendors: erasure; cloud operators: response and tenant transitions \\
\bottomrule
\end{tabular}
\end{table*}

\emph{Adaptive guardians.} Pair ordinary and adaptive submissions against learned admission while measuring retained physical harm~\cite{xu2026pwnn,alsaadi2024malignnoma}.
Declare feedback, query and implementation budgets; FPGA vendors and cloud operators should verify loadability and harm.
Compare direct and extraction-assisted runtime evasion only under the conditions of Section~\ref{sec:interactions}.
Charge profiling, optimization, repeated physical acquisition and execution to one budget; count compilation failures and rejected submissions.
Report admitted harmful designs, missed malicious inputs, false alarms, response efficacy, total cost and denominators, then harden the screen and retest against revision-aware attackers.

\emph{Model-to-implementation correspondence.} Artifact authentication~\cite{zhao2022shef} and CPU/GPU numerical compiler attacks~\cite{chen2026compilerbackdoor} motivate an unestablished FPGA check.
Compiler developers and FPGA verification teams should compare authentication alone with correspondence checking for a small quantized operator with accessible FPGA implementation, using benign and deliberately tampered implementations.
Predeclare rounding, saturation and permitted error; report mismatches, tested domain, proof-covered inputs/transformations and cost.
Test vectors do not prove equivalence, and numerical correspondence does not settle physical leakage or analog residue.

\emph{Reconfiguration as response.} Use FPGA-Patch rotation~\cite{ahmadi2023fpgapatch} and Bommana's detector-triggered reconfiguration~\cite{bommana2025dpr} as baselines.
Operators need a detection signal, reconfiguration permission and control of placement and tenant state.
Measure post-detection relocation's recalibration cost, residual attack success at a declared endpoint, latency, downtime, state correctness and remaining physical coupling.
Test release, erasure and reuse separately (Section~\ref{sec:interfaces}).
Measure whether relocation/reset removes digital state or analog aging.
Vendors should assess erasure; cloud operators should assess response, recalibration and tenant transitions.

\emph{Conditional extension to new workloads.} For autoregressive workloads with prompt processing, token generation and retained key--value state, measure phases separately, treat retained state as user data, and retest CNN-derived observation, control and timing assumptions including overlap and state lifetime.
Apply these tests without presuming transfer, established FPGA phase signatures or state leakage; omitted work does not establish absent countermeasures.

\section{Limitations and Conclusion}
\label{sec:limitations}

The frozen 62-study corpus nonexhaustively covers 2018--17~August 2026.
Role-partitioned reading received independent cross-role review and adjudication, but not independent double coding of every study or an inter-rater agreement experiment.
We did not repeat experiments; none of the reviewed defenses has third-party replication in a deployed multi-tenant setting (Section~\ref{sec:hosted})~\cite{luo2024deepshuffle,ordonez2024recompute,liu2024twolevel,baddour2025redactor}.
Principal cells omit secondary capabilities.
We merge Chaudhuri 2022 into 2023~\cite{chaudhuri2023diagnosis}; retain Palumbo as G-Admission despite prior configuration and ambiguous measurement provenance~\cite{palumbo2022bitstream}; and assign UniGuard to H by protected-model priority~\cite{yan2024uniguard}.
Gurram, Yu and Stahle-Smith are cited-version preprints~\cite{gurram2026agentsca,yu2020profiledpuf,stahlesmith2026screening}: three of 62 primary studies, not all references.

(RQ1) Instrument capabilities depend on access, valid labels and security endpoints; (RQ2) implementation and attacker control govern comparison and transfer of hosted-model extraction, fault and protection results; (RQ3) guardian admission and runtime detection alone do not establish integrated protection when the guardian itself is targeted.
The Guardian reporting gap of Section~\ref{sec:guardian} is confined to those 15 studies and does not extend to other roles.
The obligations are to test guardians, check model-to-implementation correspondence, and measure residual risk after response and reuse.

\bibliographystyle{IEEEtran}
\bibliography{aifpga_survey_refs}

\end{document}